\documentclass[aps,prd,reprint,nofootinbib,showpacs,eqsecnum,superscriptaddress,longbibliography,preprintnumbers]{revtex4-2}

\usepackage{graphicx}
\usepackage{amsmath,amssymb}
\usepackage{amsfonts}
\usepackage{xspace} 
\usepackage[usenames]{color}
\usepackage{dcolumn}
\usepackage{bm}
\usepackage{mathrsfs}
\usepackage[colorlinks=true,citecolor=blue]{hyperref}
\usepackage[all]{hypcap} 
\usepackage[utf8]{inputenc} 
\usepackage{multirow}
\usepackage{etoolbox}
\usepackage{tikz}
\usepackage[normalem]{ulem}
\usepackage{enumitem}

\usepackage[utf8]{inputenc}
\usepackage{amsmath, amsthm, amssymb}
\usepackage{orcidlink}

\begin{document}

\title{Kerr–Schild representation for general separable Carter metrics}

\author{Eloy Ay\'on-Beato\,\orcidlink{0000-0002-4498-3147}}
\email{eloy.ayon-beato@cinvestav.mx}
\affiliation{Departamento de F\'{\i}sica, Cinvestav, Av.~IPN 2508, 07360, CDMX, M\'exico}

\author{Christos Charmousis\,\orcidlink{0000-0002-5364-4753}}
\email{christos.charmousis@ijclab.in2p3.fr}
\affiliation{Université Paris-Saclay, CNRS/IN2P3, IJCLab, 91405 Orsay, France}

\author{Mokhtar Hassaine\,\orcidlink{0009-0003-3159-5916}}
\email{mokhtar.hassaine@gmail.com}
\affiliation{Instituto de Matemáticas, Universidad de Talca, Casilla 747, Talca, Chile}

\begin{abstract}
We investigate the existence of a Kerr--Schild representation for the general class of stationary and axisymmetric separable Carter metrics, in which metric functions depend arbitrarily and independently on the non-Killing coordinates. We demonstrate that, regardless of the explicit form of these functions or the underlying gravitational field equations, and the presence or not of a cosmological constant, every metric in this family admits a Kerr--Schild representation. In this decomposition, the background seed geometry belongs to the same Carter class, and we explicitly determine both the generating shear-free and geodesic null congruence and the coordinate transformations recovering the standard Boyer--Lindquist form. We illustrate our construction through several explicit spinning black hole spacetimes, including geometries with non-diagonal seed metrics and solutions ranging from gauged supergravity to nonlinear electrodynamics. This includes the Kerr-Schild form of the Taub-NUT metric, whose seed is non-diagonal, just as in the Kerr-Sen rotating black hole with cosmological constant. 
\end{abstract}

\maketitle

\section{Introduction}

The Kerr solution \cite{Kerr:1963ud} stands as one of the most remarkable solutions in General Relativity. Discovered with the aid of the Petrov classification, the metric was soon found to possess a remarkably simple and elegant underlying structure. In 1965, Kerr and Schild \cite{KerrSchild1965a,*Kerr:1965vyg,KerrSchild1965b} demonstrated that it could be written as an exact deformation of a simpler background spacetime, a formulation now widely known as the Kerr-Schild ansatz. Within this framework, the physical metric is decomposed as
\begin{eqnarray}
    \label{KSansatz}
    g_{\mu\nu}=\eta_{\mu\nu}+H\,l_{\mu}l_{\nu},
\end{eqnarray}
where $\eta$ is a seed metric, which for the Kerr geometry is nothing less than flat Minkowski spacetime, a scalar profile function $H$, and a vector field $l$ tangent to a shear-free and geodesic null congruence. This ansatz has proven highly effective for constructing rotating black-hole spacetimes, even when the seed metric is not flat. It was central to deriving rotating solutions with a cosmological constant \cite{CARTER1968399,*Carter:1968ks,Carter:1972,*Carter:2009nex,Plebanski:1975xfb} and their higher-dimensional generalizations with and without cosmological constant \cite{Myers:1986un,Gibbons:2004uw,*Gibbons:2004js}. 

Central to these constructions is the characterization of the ingredients of the Kerr–Schild ansatz. In flat spacetime this question is fully settled by the general Kerr theorem \cite{Debney:1969zz,Cox:1976,Stephani:2003tm}, and in particular by its stationary axisymmetric refinements \cite{Ayon-Beato:2015nvz,Ayon-Beato:2025owr}, which turn out to be the relevant ones for a unique description of black holes. With a cosmological constant, the situation is less complete. Indeed, although the Carter congruence on (anti-)de~Sitter [(A)dS] \cite{Carter:1972,*Carter:2009nex} has been extended to higher dimensions \cite{Gibbons:2004uw,*Gibbons:2004js}, its uniqueness among stationary axisymmetric congruences remains an open problem \cite{Higuita-Borja:2018}.

The application of the Kerr–Schild ansatz is not restricted to the construction of solutions in vacuum General Relativity. Its simple structure also suggests possible applications to theories in which gravity is coupled to additional dynamical fields, as illustrated by the charged Kerr–Newman solution \cite{Newman:1965my}. However, extending the Kerr–Schild ansatz in presence of matter source is generally more involved, since the presence of additional fields introduces further requirements for the consistency of the ansatz with the equations of motion. In particular, besides identifying an appropriate seed geometry and its associated null geodesic congruence, one must specify suitable configurations for the additional fields in the seed spacetime and determine how they transform under the Kerr–Schild deformation. These requirements can impose nontrivial restrictions on the ansatz or even reveal additional structures associated with it. This is particularly illustrative in Einstein–Maxwell theory, where requiring the gauge potential to be proportional to the null geodesic vector field leads to a consistent Kerr–Schild extension only for the purely electric Kerr–Newman black hole \cite{Newman:1965my}. How to extend the ansatz further to include the Kerr–Newman dyonic generalization \cite{Demianski:1966} has only recently been understood, thanks to the discovery of an additional vector related to $l$ by Poincar\'e dualization \cite{Ayon-Beato:2025ahb}. A similar treatment applies to some nonlinearly charged black holes with cylindrical symmetry \cite{Ayon-Beato:2026b}. Note also that the electrically charged construction only works in four dimensions and, as a consequence, no analog of the Kerr–Newman solution is currently known in higher-dimensional Einstein–Maxwell theory.

Despite these difficulties, the Kerr–Schild generating method has recently been extended to higher-order scalar–tensor theories, in particular to shift-symmetric DHOST theories \cite{Langlois:2015cwa}. The key requirement, implemented in the static case, is that the kinetic term of the scalar field remains invariant under the Kerr–Schild deformation of the metric. This condition allows one to construct black hole solutions starting from simple seed geometries. This approach has led to finding regular black holes with nontrivial scalar hair \cite{Babichev:2020qpr}, providing an explicit example of the potential of the Kerr–Schild method beyond vacuum General Relativity. These results motivate a systematic investigation of more general geometries and their associated null congruences, which could provide a useful starting point for extending the approach to rotating solutions in a broader class of gravitational theories.

These considerations also raise a more general question of geometrical nature: to what extent does the Kerr–Schild structure extend beyond the particular form of the Kerr solution and its well-known generalizations? \emph{Are there classes of geometries for which the existence of a suitable seed metric and an associated shear-free and null geodesic congruence can be established independently of the specific gravitational dynamics?} 

Another similarly efficient strategy for characterizing spinning black holes is the class of separable metrics originally introduced by Carter \cite{CARTER1968399,*Carter:1968ks,Carter:1972,*Carter:2009nex} and independently by Pleba{\'n}ski a few years later \cite{Plebanski:1975xfb}. Concretely, it includes generalizations of the Kerr black hole keeping the integrable nature of free-falling particles inherent to this spacetime \cite{Carter:1968rr}. The separability of the Hamilton–Jacobi equation for geodesic motion \cite{Carter:1968rr} is a well-known property of the Kerr spacetime in Boyer–Lindquist coordinates \cite{Boyer:1966qh}. In particular, separability by products of the related Klein-Gordon equation implies additive separability of the corresponding Hamilton-Jacobi equation. Carter's important insight was to use this property not merely as a feature of a known solution, but as a guiding principle for constructing a more general family of stationary and axisymmetric metrics admitting this property. In other words, providing a class of nontrivial practical spacetimes where Physics can actually be accomplished by means of the separability of its main equations. The above requirements of separability impose strong restrictions on the inverse metric, whose components can be expressed, after multiplication by an appropriate conformal factor, in terms of functions depending separately on the non-Killing coordinates. This structure gives rise to an additional constant of geodesic motion, the Carter constant \cite{Carter:1968rr}, associated with a rank-2 irreducible Killing tensor \cite{Walker:1970un}. In the Kerr geometry, this hidden symmetry admits a deeper geometrical interpretation in terms of a Killing–Yano tensor, whose square generates the corresponding Killing tensor. More generally, in the higher-dimensional Kerr–NUT–(A)dS family \cite{Gibbons:2004uw,*Gibbons:2004js}, these properties are related to the existence of a principal conformal Killing–Yano tensor, which generates a tower of (hidden) symmetries guaranteeing not only the complete integrability of geodesic motion but also the separability of equations related to diverse spins \cite{Krtous:2006,Frolov:2017kze}.

In this paper we show that the general separable Carter class of metrics \cite{CARTER1968399,*Carter:1968ks,Carter:1972,*Carter:2009nex,Plebanski:1975xfb} is a natural starting point for addressing this question about Kerr–Schild structures. We begin with the Carter metrics without a cosmological constant and show that the Kerr–Schild ansatz can be implemented independently of the explicit form of the free functions. To do so, we choose a seed metric that itself belongs to the Carter class and identify an associated stationary axisymmetric, shear-free, null geodesic congruence.

We then consider the Carter class of metrics in the presence of a cosmological constant, following the original and non-trivial extension of the four-dimensional Kerr-(A)dS solution \cite{CARTER1968399,*Carter:1968ks,Carter:1972,*Carter:2009nex,Plebanski:1975xfb}. It is important to mention here that conventional solution generating techniques fail when we switch on the cosmological constant (see for example \cite{Charmousis:2006fx,Astorino:2012zm}) and Carter's nontrivial extension of the Kerr solution is one of the quite rare counterexamples to this. Similarly, we find that the Kerr-Schild representation extends to the case of a cosmological constant for the Carter class of metrics. Following Carter's Kerr-(A)dS construction, we introduce an additional constant evading thus conical singularities without redefining the time or azimuthal coordinates. The seed metric and its shear-free and null geodesic congruence are then identified following the same procedure as in the case without a cosmological constant.

The remainder of the paper is organized as follows. In the next section, we review the class of stationary and axisymmetric separable Carter metrics without a cosmological constant and show that every geometry in this family admits a Kerr--Schild representation. We explicitly identify the corresponding Carter seed metric, the generating shear-free and null geodesic congruence, and the coordinate transformations connecting the Kerr--Schild and Boyer--Lindquist coordinates, illustrating a non-diagonal seed example with the Taub--NUT spacetime. In Sec.~\ref{sec:cosmo}, we extend this parametrization incorporating a cosmological constant and establish the generalized Kerr--Schild decomposition also in this case. We then apply the construction to the Kerr--Sen--AdS$_4$ geometry of gauged Einstein--Maxwell--dilaton--axion theory. Finally, we summarize our results providing more explicit examples in TABLE \ref{tab:CarterExamples} of Sec.~\ref{sec:conclusions}, where additionally, we discuss open directions including the uniqueness of the null congruences, and the potential extensions to the broader Benenti--Francaviglia family of integrable metrics \cite{Benenti:1979erw}.

\section{Kerr-Schild form of the Carter metrics}

The properties that define the separable class of metrics \cite{CARTER1968399,*Carter:1968ks,Carter:1972,*Carter:2009nex,Plebanski:1975xfb} have, a priori, nothing to do with the existence of a Kerr–Schild representation. We will nevertheless show that the class does admit such a structure. The Carter class of metrics reads
\begin{align}
ds^2&=\Sigma\left(\frac{dr^2}{\Delta_r}
+\frac{d\mu^2}{\Delta_\mu}\right)
+\frac{1}{\Sigma}\Bigl[
\Delta_\mu(C_r\,dt-Z_r\,d\phi)^2 \notag \\
&\phantom{=}\
-\Delta_r(C_\mu\,dt-Z_\mu\,d\phi)^2
\Bigr], \label{Cartermg}
\end{align}
where
\begin{equation}
\Sigma=C_\mu Z_r-C_r Z_\mu.
\end{equation}
Here, \(Z_r\) and \(\Delta_r\) are functions of \(r\) only, while \(Z_\mu\) and \(\Delta_\mu\) depend only on \(\mu\), and \(C_r\), \(C_\mu\) are constants. The metric is stationary and axisymmetric, with commuting Killing vector fields \(\partial_t\) and \(\partial_\phi\), respectively. The above structure guarantees the complete separability of the Hamilton-Jacobi and Klein-Gordon equations. 

Quite remarkably we can find the Kerr-Schild representation for the entire class of geometries \eqref{Cartermg}. Indeed, metric \eqref{Cartermg} can be written as
\begin{equation}
\label{KSC}
ds^2=ds_0^2+\frac{C_\mu^2\left(\Delta_{r,0}-\Delta_r\right)}{\Sigma}\,l\otimes l,
\end{equation}
where the seed, $ds_0^2$, is obtained from the original Carter metric by replacing $\Delta_r$ with 
\[
\Delta_{r,0}\equiv \Delta_r\big|_{M=0},
\]
defined as the zero-mass limit of the radial metric function. In the Kerr-Schild coordinates $(T,r,\mu,\Phi)$, the seed metric then reads
\begin{align}
ds_0^2&=\Sigma\left(\frac{dr^2}{\Delta_{r,0}}
+\frac{d\mu^2}{\Delta_\mu}\right)
+\frac{1}{\Sigma}\Bigl[
\Delta_\mu(C_r\,dT-Z_r\,d\Phi)^2 \notag \\
&\phantom{=}\
-\Delta_{r,0}(C_\mu\,dT-Z_\mu\,d\Phi)^2
\Bigr], \label{Cartermgseed}
\end{align}
and the associated null one-form is in turn given by
\begin{eqnarray}
\label{congCarter}
l=dT+\frac{\Sigma}{C_\mu \Delta_{r,0}}dr-\frac{Z_\mu}{C_\mu}d\Phi.
\end{eqnarray}
With respect to the seed metric, we see that $l$ defines a shear-free and null geodesic congruence. The original Carter metric in Boyer--Lindquist coordinates \eqref{Cartermg} is recovered from the Kerr--Schild form \eqref{KSC} through the coordinate transformations
\begin{eqnarray*}
dT&=&dt+Z_r\,\frac{\Delta_{r,0}-\Delta_r}
{\Delta_{r,0}\,\Delta_r}\,dr,\\
d\Phi&=&d\phi+C_r\frac{\Delta_{r,0}-\Delta_r}
{\Delta_{r,0}\,\Delta_r}\,dr.
\end{eqnarray*}

It is important to emphasize  that the Kerr--Schild representation \eqref{KSC} applies irrespective of whether the seed metric is diagonal or not. In fact, for the Schwarzschild or Kerr solutions, the following condition is satisfied (see  TABLE \ref{tab:CarterExamples})
\[
\Delta_\mu C_r Z_r=\Delta_{r,0}C_\mu Z_\mu,
\]
and, hence the corresponding seed metric \eqref{Cartermgseed} is therefore diagonal. Our Kerr--Schild representation does not rely on this condition. In particular, the condition fails for the Taub--NUT solution \cite{Taub:1950ez,*Newman:1963yy} analyzed below, whose seed metric is non-diagonal.

\subsection*{Example: The Taub-NUT solution}

Let us now exhibit this case as an example of a Kerr--Schild representation with a non-diagonal seed metric. To our knowledge this single Kerr--Schild representation with a nontrivial seed metric is new for this stationary spacetime (see \cite{Luna:2015paa} for a double Kerr Schild form, that is inherited from the general type-$D$ solutions \cite{Plebanski:1976gy,*Plebanski:1976S}, and \cite{Kim:2024dxo} for the Taub-NUT instanton single form).

Consider the Taub-NUT solution \cite{Taub:1950ez,*Newman:1963yy} corresponding to a Carter class with $C_r=0$ (see  TABLE \ref{tab:CarterExamples}), and whose metric is given by
\begin{align}
\label{TaubNUT}
ds^2 &= (r^2+N^2)\left(\frac{dr^2}{\Delta_r}
+\frac{d\mu^2}{1-\mu^2}\right) \notag\\
&\phantom{=}\ +\frac{1}{r^2+N^2}\bigg(
(1-\mu^2)(r^2+N^2)^2\,d\phi^2\notag\\
&\phantom{=}\ -\Delta_r
\left(dt+2N\mu\,d\phi\right)^2\bigg),
\end{align}
where $\Delta_r=r^2-2Mr-N^2$. Following our general construction the Taub-NUT metric has a Kerr-Schild representation, {\small
\begin{align}
\label{TaubNUTKS}
ds^2 &= (r^2+N^2)
\left(\frac{dr^2}{\Delta_{r,0}}
+\frac{d\mu^2}{1-\mu^2}\right)
+\frac{1}{r^2+N^2} \notag \\
&\phantom{=}\
\times\biggl[(1-\mu^2)(r^2+N^2)^2d\phi^2
-\Delta_{r,0}\left(dT+2N\mu\,d\Phi\right)^2\biggr] 
\notag \\
&\phantom{=}\
+\frac{2Mr}{r^2+N^2} \left( dT+\frac{r^2+N^2}{r^2-N^2}dr+2N\mu\, d\phi\right)^2,
\end{align}}%
with $\Delta_{r,0}=\Delta_r\big|_{M=0}=r^2-N^2$ provided the following redefinition of the time coordinate
\[
dT=dt+\frac{2Mr\, (r^2+N^2)}{\Delta_{r}\Delta_{r,0}}dr.
\]
It is clear that the seed metric in \eqref{TaubNUTKS} corresponds to a zero mass limit of the Taub-NUT solution \eqref{TaubNUT}, and is not diagonal.

\section{Inclusion of a cosmological constant \label{sec:cosmo}}

We now consider a slight reparameterization of the class \eqref{Cartermg}, which is more suitable when a cosmological constant is included. We do so by introducing an additional constant \(\Xi\) which evades the presence of conical deficit as in the case of Kerr-(A)dS \cite{CARTER1968399,*Carter:1968ks,Carter:1972,*Carter:2009nex}. 
We have,
\begin{align}
ds^2&=\tilde{\Sigma}\left(\frac{dr^2}{\Delta_r}+\frac{d\mu^2}{\Delta_\mu}\right) 
+\frac{1}{\tilde\Sigma}\Bigl[
\Delta_\mu(C_r\,dt-Z_r\,d\phi)^2 \notag \\
&\phantom{=}\
-\Delta_r(C_\mu\,dt-Z_\mu\,d\phi)^2
\Bigr], \label{GenCartermg}
\end{align}
where now 
\begin{equation}
\tilde\Sigma=\Xi^2\left(C_\mu Z_r-C_r Z_\mu\right),
\end{equation}
and the same dependence of the metric functions on \(r\) and \(\mu\). The constant \(\Xi\) accounts for the angular normalization, and we recover the usual Carter form when \(\Lambda=0\), corresponding to  \(\Xi=1\). Several well-known solutions, including Schwarzschild, Kerr--Newman, Kerr--Sen and their (A)dS extensions, can be recovered as particular cases of this parametrization by choosing the functions and constants appropriately, as summarized in our TABLE \ref{tab:CarterExamples}.

In complete analogy with the previous case, the general metric \eqref{GenCartermg} admits a Kerr-Schild representation, allowing it to be decomposed into a background seed geometry plus a null perturbation as
\begin{equation}
\label{KSCL}
ds^2 = ds_0^2 + \frac{C_\mu^2\left(\Delta_{r,0}-\Delta_r\right)}{\tilde{\Sigma}}\, l\otimes l,
\end{equation}
where the seed metric $ds_0^2$ is obtained directly from \eqref{GenCartermg} by setting $\Delta_r = \Delta_{r,0}$ and adopting the coordinates $(T,r,\mu,\Phi)$. On the other hand, the related shear-free and null geodesic congruence has tangent vector 
\begin{equation}
\label{congCarterLambda}
l = dT + \frac{\tilde\Sigma}{C_\mu \Delta_{r,0}}\,dr - \frac{Z_\mu}{C_\mu}\,d\Phi.    
\end{equation}
Finally, one can recover the standard Boyer-Lindquist form of the metric \eqref{GenCartermg}, eliminating the non-circular cross-terms introduced by the Kerr-Schild ansatz, via the following coordinate transformations
\begin{align*}
  dT &= dt + Z_r\,\frac{\Delta_{r,0}-\Delta_r}{\Delta_{r,0}\,\Delta_r}\,\Xi^2\, dr,\\
  d\Phi &= d\phi + C_r\,\frac{\Delta_{r,0}-\Delta_r}{\Delta_{r,0}\,\Delta_r}\,\Xi^2\, dr.
\end{align*}

\subsection*{Example: The Kerr-Sen-AdS solution}

We now consider the Kerr-Sen-AdS$_4$ geometry which is an exact solution of four-dimensional gauged Einstein-Maxwell-dilaton-axion (EMDA) theory \cite{Sen:1992ua}. The corresponding Lagrangian density for the metric, dilaton $\phi$, axion $\chi$, and electromagnetic potential $A$ is
\begin{align*}
{\mathcal{L}}&=
\sqrt{-g}\biggl(R
-\frac{1}{2}(\partial\phi)^2
-\frac{1}{2}e^{2\phi}(\partial\chi)^2
-e^{-\phi} F_{\mu\nu} F^{\mu\nu}
\\
&\phantom{=}\
+\frac{1}{l^2}
\left[4+e^{-\phi}
+e^{\phi}(1+\chi^2)\right]
\biggr)
+\frac{\chi}{2}\,
\epsilon^{\mu\nu\rho\lambda}
F_{\mu\nu} F_{\rho\lambda},\nonumber
\end{align*}
where $ F=d A$, and $l$ denotes the AdS curvature
scale. The Kerr-Sen-AdS$_4$ solution can be expressed in Boyer--Lindquist coordinates as
\begin{align}
ds^2
&=-\frac{\Delta_r}{\tilde \Sigma}
\left(\frac{dt}{\Xi}-\frac{a(1-\mu^2)}{\Xi}d\phi\right)^2
+{\tilde \Sigma}\left(\frac{dr^2}{\Delta_r}
+\frac{d\mu^2}{\Delta_\mu}\right)
\nonumber\\
&\phantom{=}\
+\frac{\Delta_\mu}{\tilde \Sigma}
\left(
a\frac{dt}{\Xi}-\frac{r^2+2br+a^2}{\Xi}d\phi
\right)^2, \label{KerrSenAdSmetric}
\end{align}
where we have defined 
\begin{eqnarray}
\tilde \Sigma &=& r^2+2br+a^2\mu^2,
\nonumber\\
\Delta_r
&=&
\left(1+\frac{r^2+2br}{l^2}\right)
(r^2+2br+a^2)-2mr,
\nonumber\\
\Delta_\mu
&=&(1-\mu^2)\left(1-\frac{a^2}{l^2}\mu^2\right),
\quad
\Xi=1-\frac{a^2}{l^2}.
\end{eqnarray}
On the other hand, the field solutions are given by 
\begin{eqnarray*}
A
&=&\frac{qr}{\tilde \Sigma\, \Xi}
\left(dt-{a(1-\mu^2)}d\phi\right),
\nonumber\\
\phi
&=&\ln\left(
\frac{r^2+a^2\mu^2}{\tilde \Sigma}
\right),
\qquad
\chi
=\frac{2ba\mu}{r^2+a^2\mu^2}. \label{KerrSenAdSmatter}
\end{eqnarray*}
Note that $m$, $a$, and $q$ denote the
mass, rotation, and electric charge
parameters, respectively. The additional constant $b$ is fixed as $b=q^2/(2m)$. 

One can see that the Kerr-Sen-AdS$_4$ solution can be parametrized in the form of \eqref{GenCartermg} where the metric functions are given in the TABLE \ref{tab:CarterExamples}. In this case, the seed metric corresponds to \eqref{KerrSenAdSmetric} with coordinates $(T,r,\mu,\Phi)$ and with   $\Delta_r=\Delta_{r,0}:=\left(1+\frac{r^2+2br}{l^2}\right)
(r^2+2br+a^2)$. On the other hand, the shear-free and null geodesic congruence is given by 
\[
l=dT+\frac{\tilde\Sigma \,\Xi}{\Delta_{r,0}}dr-a(1-\mu^2)d\Phi,
\]
while the Kerr-Schild profile \eqref{KSCL} is 
\[
H(r,\mu)=\frac{C_\mu^2\left(\Delta_{r,0}-\Delta_r\right)}{\tilde{\Sigma}}=\frac{2mr}{(r^2+2br+a^2\mu^2)\, \Xi^2}.
\]
Note that, as it happens as well for the purely electric Kerr-Newman solution, the solution for the gauge potential $A$ is proportional to the congruence $l$ modulo a gauge transformation. 

\begingroup
\squeezetable
\begin{table*}[t]
\caption{Examples of black hole solutions and their corresponding Carter metric functions, 
$\Xi=1+\lambda a^2$.
\label{tab:CarterExamples}}
\setlength{\tabcolsep}{5.5pt}
\renewcommand{\arraystretch}{2}
\begin{tabular}{|l|c|c|c|c|c|c|}
\hline
Solution & $C_{\mu}$ & $C_r$ & $Z_r$ & $Z_{\mu}$ & $\Delta_r$ & $\Delta_{\mu}$ \\
\hline\hline
Schwarzschild \cite{Schwarzschild:1916uq} & $1$ & $0$ & $r^2$ & $0$ & $r^2-2Mr$ & $1-\mu^2$ \\
\hline
Taub--NUT \cite{Taub:1950ez,*Newman:1963yy} & $1$ & $0$ & $r^2+N^2$ & $-2N\mu$ & $r^2-2Mr-N^2$ & $1-\mu^2$ \\
\hline
Kerr \cite{Kerr:1963ud,KerrSchild1965a,*Kerr:1965vyg,KerrSchild1965b}& $1$ & $a$ & $r^2+a^2$ & $a(1-\mu^2)$ & $r^2-2Mr+a^2$ & $1-\mu^2$ \\
\hline
Kerr--Newman \cite{ Newman:1965my}& $1$ & $a$ & $r^2+a^2$ & $a(1-\mu^2)$ & $r^2-2Mr+a^2+q^2$ & $1-\mu^2$ \\
\hline
Kerr--Sen \cite{Sen:1992ua}& $1$ & $a$ & $r^2+a^2+2br$ & $a(1-\mu^2)$ & $r^2-2Mr+a^2+2br$ & $1-\mu^2$ \\
\hline
Garc\'ia \cite{Garcia-Diaz:2021bao,*DiazGarcia:2022jpc,Ayon-Beato:2022dwg} & $1$ & $a$ & $r^2+a^2$ & $a(1-\mu^2)$ & $r^2-2Mr+a^2+(p^2+q^2)[1-\beta(r^2+a^2)]^2$ & $1-\mu^2$ \\
\hline
Kerr--(A)dS \cite{CARTER1968399,*Carter:1968ks,Carter:1972,*Carter:2009nex,Plebanski:1975xfb,Gibbons:2004js}& $1/\Xi$ & $a/\Xi$ & $(r^2+a^2)/\Xi$ & $a(1-\mu^2)/\Xi$ & $(r^2+a^2)(1-\lambda r^2)-2Mr$ & $(1+\lambda a^2\mu^2)(1-\mu^2)$ \\
\hline
Kerr--Sen--(A)dS \cite{Sen:1992ua}& $1/\Xi$ & $a/\Xi$ & $(r^2+a^2+2br)/\Xi$ & $a(1-\mu^2)/\Xi$ & $(r^2+a^2+2br)(1-\lambda(r^2+2br))-2Mr$ & $(1+\lambda a^2\mu^2)(1-\mu^2)$ \\
\hline
\end{tabular}
\end{table*}
\endgroup

\section{Conclusions\label{sec:conclusions}}

In this work, we have found the Kerr--Schild representation for the general class of stationary and axisymmetric separable Carter metrics. We have shown that the existence of the Kerr--Schild representation is an intrinsic geometric property of the entire family, independent of the explicit functional form of the metric components or the underlying gravitational field equations. Any metric in the Carter class can be decomposed into a background seed geometry—which itself belongs to the Carter family—and a linear deformation along a shear-free and null geodesic congruence. Crucially, this construction does not require the seed metric to be diagonal, as we explicitly exhibit in the case of the Taub--NUT spacetime \cite{Taub:1950ez,*Newman:1963yy}.
As summarized in TABLE~\ref{tab:CarterExamples} and illustrated in detail through the Kerr--Sen--AdS$_4$ geometry of gauged Einstein--Maxwell--dilaton--axion theory \cite{Sen:1992ua}, this framework unifies a wide variety of black hole solutions across General Relativity and modified gravity theories, offering a systematic starting point for constructing new rotating solutions in the presence of matter source. 

A particularly interesting case is that of bigravity \cite{deRham:2010kj,*Hassan:2011zd}, where the Kerr-Schild ansatz is crucial for a manageable treatment of interaction terms \cite{Ayon-Beato:2015qtt}, allowing a transparent derivation of spinning black holes \cite{Babichev:2014tfa,Ayon-Beato:2015qtt}. However, starting from Minkowski or (A)dS seeds only produce the already known black holes of General Relativity. This is where the new representations introduced here are promising, since they could give rise to more general black hole configurations inherent to bigravity theory.

Our findings also raise several natural questions for future work. First, it would be interesting to determine whether the stationary and axisymmetric shear-free and null geodesic congruences \eqref{congCarter} and \eqref{congCarterLambda} are unique for a given seed metric within the general Carter class, extending the uniqueness proof previously established for the Kerr spacetime \cite{Ayon-Beato:2015nvz}. 

Second, the Carter class is characterized by the separability of the Hamilton--Jacobi equation and the existence of an irreducible rank-2 Killing tensor. Understanding the geometric relationship between hidden symmetries, complete integrability of geodesic motion, and the existence of a Kerr--Schild representation remains an open question. An important point in this direction is that the Carter class does not exhaust the geometries admitting Hamilton--Jacobi separability. Indeed, a more general class of separable metrics was identified by Benenti and Francaviglia \cite{Benenti:1979erw}. Applying their theorem, the authors in \cite{Papadopoulos:2018nvd} showed that there exists a local coordinate system $(t,r,\mu,\phi)$ of the Boyer--Lindquist type, in which the most general metric within this class takes the form {\small
\begin{align}
ds^2 &= (A_1 + B_1) \left[ \frac{dr^2}{A_2} + \frac{d\mu^2}{B_2} \right] 
+\frac{(A_1 + B_1)}{\Delta}\biggl( (A_5 + B_5) d\phi^2 \notag \\
&\phantom{=}\
- 2(A_4 + B_4) dt \, d\phi + (A_3+ B_3) dt^2\biggr),\label{papas}
\end{align}
where $A_i=A_i(r)$ and $B_i=B_i(\mu)$, and
\begin{equation*}
\Delta = \left(A_3 + B_3\right)\left(A_5 + B_5\right)-\left(A_4 + B_4\right)^2.
\end{equation*}}%
It is therefore natural to investigate whether this broader family of separable metrics also admits a Kerr--Schild representation. In particular, one would like to identify the corresponding seed geometries and null congruences, and determine whether the hidden symmetries responsible for Hamilton--Jacobi separability impose any restrictions on the existence of such a decomposition. A positive result would extend the connection between hidden symmetries and Kerr--Schild structure beyond the Carter class.

Another interesting direction for future research would be to investigate the conditions under which disformal transformations preserve the Kerr-Schild structure of a spacetime. In a previous construction \cite{Anson:2020trg} and \cite{BenAchour:2020fgy}, starting from a stealth Kerr solution \cite{Charmousis:2019vnf}, it was shown that although the original Kerr geometry admits a Kerr-Schild representation, the resulting disformal geometry does not appear to retain this property. This raises the question of whether there exist specific classes of disformal transformations for which the Kerr-Schild structure is preserved. In particular, identifying the conditions on the disformal transformation and on the scalar field configuration that allow the transformed metric to retain a Kerr-Schild form could provide further insights into the geometric properties of disformal spacetimes and their relation to exact solutions of higher-order scalar-tensor theories. On the contrary, it may be, that certain disformal transformations do not preserve a Kerr-Schild structure as is the case of disformal Kerr metrics \cite{Anson:2020trg} for example. In such a case it would be interesting to identify the element  in the class of disformally related metrics that admits a Kerr-Schild chart. Using the Kerr-Schild mechanism and solving in this case would provide the remaining geometries by disformal transformation.

Finally, the García spinning solution \cite{Garcia-Diaz:2021bao,*DiazGarcia:2022jpc} of the NLE identified in \cite{Ayon-Beato:2022dwg} fits naturally into the Carter parametrization summarized in TABLE~\ref{tab:CarterExamples}. This strongly suggests that a simpler derivation of this nonlinearly charged solution is possible, based on its Kerr--Schild decomposition and on the dyonic version of the ansatz introduced in Ref.~\cite{Ayon-Beato:2025ahb}, which was recently applied successfully to cylindrical black holes \cite{Ayon-Beato:2026b}.

\section*{Acknowledgments}

C.C. acknowledges partial support by the French National Research Agency (ANR) via Grant No.
ANR-22-CE31-0015-01 associated with the project Strong. The work of M.H. is partially supported by ANID FONDECYT Regular Grant No. 1260479. M.H. would like to thank IJCLab, Université Paris-Saclay, for its hospitality, where part of this work was carried out. We would like to thank Eugeny Babichev and Ulises Hernandez for useful discussions.

\bibliography{References}
\end{document}